\ifx\XeTeXversion\undefined\pdfoutput=1\fi
\documentclass[journal]{IEEEtran}
\usepackage[T1]{fontenc}
\usepackage{graphicx}
\usepackage{booktabs}
\usepackage{array}
\usepackage{amsmath}
\usepackage{amssymb}
\usepackage[table]{xcolor}
\usepackage{listings}
\usepackage{tikz}
\usetikzlibrary{arrows.meta,positioning,calc}
\tikzset{
  hum/.style={draw=orange!75!black, fill=yellow!20, rounded corners=2pt, align=center, font=\scriptsize},
  llm/.style={draw=blue!65!black, fill=blue!11, rounded corners=2pt, align=center, font=\scriptsize},
  tool/.style={draw=black!55, fill=black!7, rounded corners=2pt, align=center, font=\scriptsize},
  api/.style={draw=teal!70!black, fill=teal!10, rounded corners=2pt, align=center, font=\scriptsize},
  gate/.style={draw=purple!65!black, fill=purple!8, rounded corners=2pt, align=center, font=\scriptsize},
  arr/.style={->, >=Stealth, thick, draw=black!75},
  darr/.style={->, >=Stealth, thick, dashed, draw=orange!80!black},
  lab/.style={font=\tiny, align=center, fill=white, inner sep=1pt}
}

\newcommand{\tsuTrainRows}{3,428}
\newcommand{\ninebGpuH}{4.68}

\usepackage[hidelinks]{hyperref}

\newcommand{\TSU}{\textsc{Tsumiki}}
\newcommand{\VT}{\textit{VibeTapeout}}

\begin{document}

\title{\TSU{}: Local Open-Weight LLMs for Analog IC Layout Behind the Foundry Firewall}

\author{Kentaro Yoshioka%
\thanks{K.~Yoshioka is with the Department of Electronics and Electrical Engineering, Keio University, Yokohama, Japan (e-mail: \texttt{kyoshioka47@keio.jp}). This work was supported in part by JST Next-generation Edge AI Semiconductor Grant Number JPMJES2515.}}

\maketitle

\begin{abstract}
Foundry PDKs are confidential, so LLM-driven analog layout must run on local open-weight models---yet a 27B open model scripting raw mask polygons passes 0 of 20 SKY130 circuits.
In \TSU{}, the LLM never draws polygons: it writes a short Python program of layout intent, a deterministic compiler and router emit the GDS, and an independent verifier grades only that GDS (DRC, LVS, analog constraints, post-layout simulation).
Fine-tuned on \tsuTrainRows{} verified SKY130 layouts and repairs, a 27B model on two consumer GPUs solves 155 of 164 held-out leaf blocks within four verifier-guided runs (66--76\% in one run), statistically indistinguishable from two frontier closed models (157, 154) and far ahead of non-LLM placers (54--55).
On 58--110-device subsystems, where flat synthesis fails for every model ($\le$4 of 16), composing verified subcircuits recovers 12 of 16 locally (closed models: 15 and 10) and 6 of 6 on unseen holdouts.
Behind the foundry firewall, swapping only the compiler backend transfers a SKY130-trained checkpoint with zero retraining to confidential commercial 65-nm planar CMOS (18/32 [56\%] Calibre DRC+LVS+density pass; 28/32 LVS) and 16-nm FinFET (11/32 [34\%] pass with $0.35\times$ compiler pitch rescaling), demonstrating end-to-end analog layout generation across commercial nodes entirely on-premise.
Code, the 195-task SKY130 evaluation benchmark, and open-weight 9B/27B LoRA models are publicly available at \url{https://keio-csg.github.io/tsumiki/}.
\end{abstract}


\section{Introduction}
\label{sec:intro}
Commercial process design kits (PDKs), design rules, and transistor models are strictly confidential and cannot be uploaded to cloud LLM APIs.
While cloud coding agents can already drive end-to-end analog layout loops on the open SkyWater 130-nm PDK (SKY130)~\cite{sky130,vibetapeout}, industrial adoption behind the foundry firewall requires \emph{locally deployable, open-weight models} running on on-premise GPUs.
Yet out-of-the-box open models fail when scripting raw mask geometry directly (0 of 20 SKY130 circuits).

\begin{figure*}[t]\centering
\includegraphics[width=0.98\textwidth]{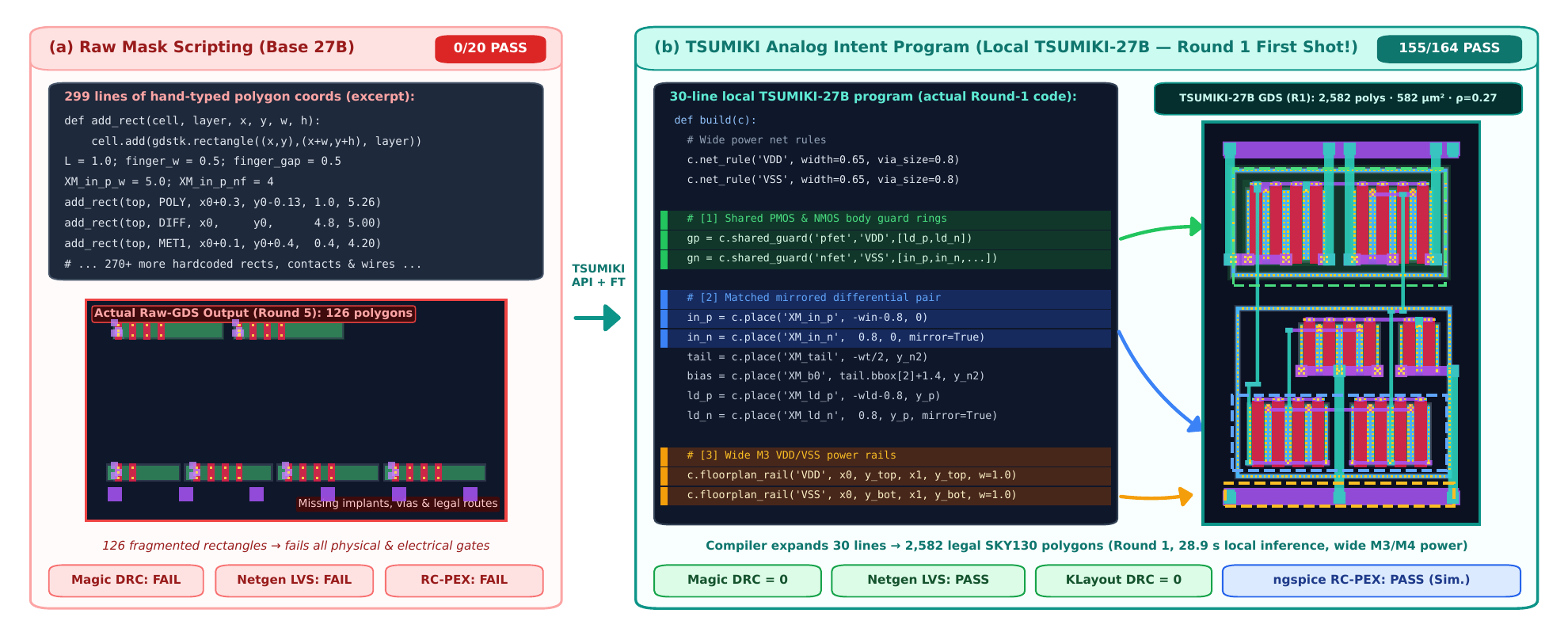}
\caption{Same 27B base architecture and 5-transistor differential OTA specification. (a)~Raw \texttt{gdstk} scripting yields 299 lines of brittle coordinates and 126 fragmented rectangles that fail Magic DRC, Netgen LVS, and ngspice RC-PEX (0/20 on RC-PEX-20). (b)~In \TSU{}, a local fine-tuned 27B model writes 30 lines of analog layout intent (color-linked to physical structures); the deterministic compiler emits 2,582 verified SKY130 polygons passing every gate in Round~1 on local GPUs.}
\label{fig:framework}
\end{figure*}

We introduce \TSU{} (Japanese for \emph{wooden building blocks}; Fig.~\ref{fig:framework}).
The LLM writes 25--60 lines of Python stating analog floorplan and matching intent; a process-specific compiler and router emit PCells, wires, and GDS; and an independent GDS-only verifier returns deterministic repair feedback.
At leaf-block scale, this interface plus \tsuTrainRows{} verified open-PDK examples lets a local 27B specialist on two consumer GPUs solve 155 of 164 held-out tasks (94.5\%) within four verifier-guided runs---statistically indistinguishable from \texttt{gpt-6.1-terra} (154) and \texttt{gpt-6.1-sol} (157; exact McNemar $p \ge 0.77$; Section~\ref{sec:results}).
Our contributions are threefold:
\begin{enumerate}
  \item \textbf{Intent-level layout API and GDS-only verifier (Section~\ref{sec:api}):} A netlist-bound Python interface at the abstraction of constraint-driven custom layout tools, graded solely on the emitted GDS by Magic DRC~\cite{magic}, Netgen LVS~\cite{netgen}, geometric constraint checks, and ngspice RC-PEX~\cite{ngspice}.
  \item \textbf{Family-separated benchmark and local specialists (Sections~\ref{sec:data}--\ref{sec:results}):} \tsuTrainRows{} verified SKY130 layouts and repairs across 263 circuit families, 180 evaluation tasks from 90 unseen families, and local 9B/27B specialists matching \texttt{claude-haiku} on one GPU and frontier closed models on two.
  \item \textbf{Hierarchical scaling and zero-retraining commercial transfer (Sections~\ref{sec:hard}--\ref{sec:crossnode}):} Composing verified leaves breaks the flat synthesis cliff on 58--110-device subsystems (12/16 on Hard-16 and 6/6 on unseen holdouts vs.\ 0--4/16 flat), and swapping only the compiler backend transfers a SKY130 checkpoint without retraining to commercial 65-nm CMOS (18/32) and 16-nm FinFET (11/32 with $0.35\times$ pitch scaling).
\end{enumerate}

We release the \TSU{} API v1.0 compiler, GDS-only verifier, 195-task SKY130 benchmark, and 9B/27B LoRA adapters at \url{https://keio-csg.github.io/tsumiki/}; the \tsuTrainRows{} lab training trajectories and commercial-PDK backends remain private and on-premise.

\section{Background}
\label{sec:background}
Analog layout automation spans three paradigms.
Procedural generator frameworks---such as BAG/BAG2~\cite{bag,bag2}, LAYGO~\cite{laygo}, FASoC~\cite{fasoc}, and OpenSAR~\cite{opensar}---encode expert floorplans in reusable Python templates that produce high-quality silicon across sizing corners, at the cost of manual engineering per topology~\cite{chipgen}.
Constraint-driven place-and-route engines such as ALIGN~\cite{align} and MAGICAL~\cite{magical} extract constraints and run automated placement and routing directly from netlists, trading custom floorplanning flexibility for push-button flow.

Recent LLM approaches address RTL synthesis~\cite{chipchat,verilogeval}, domain chat~\cite{chipnemo}, SPICE netlist generation~\cite{analogcoder}, interactive layout editing~\cite{layoutcopilot}, Python-API SKY130 synthesis via OpenFASOC/GLayout~\cite{glayout}, and template-constrained SAR ADC design~\cite{atlas}.
\VT{}~\cite{vibetapeout} showed that cloud coding agents can drive mixed-signal post-layout verification loops via shell EDA wrappers, while noting that local open models struggled on physical debugging when foundry confidentiality ruled out cloud APIs.
\TSU{} targets this local open-weight gap directly.

\section{\TSU{} Layout API and GDS-Only Verifier}
\label{sec:api}

\subsection{Why High-Level Analog Intent Instead of Raw GDS?}
\begin{figure*}[t]\centering
\resizebox{0.96\textwidth}{!}{\begin{tikzpicture}[font=\scriptsize]
  \draw[draw=red!65!black, fill=red!3, rounded corners=3pt, line width=0.8pt]
    (0, 4.82) rectangle (17.2, 7.50);
  \node[anchor=west, font=\footnotesize\bfseries, text=red!75!black] at (0.25, 7.22)
    {(a) Direct Raw GDS / Polygon Scripting (Fragile for 9B--27B Open-Weight LLMs)};

  \node[anchor=north west, draw=red!45!black, fill=white, rounded corners=2pt, inner sep=3.5pt, align=left, font=\tiny\ttfamily, text width=7.5cm] at (0.25, 6.92) {
    \textcolor{gray}{\# LLM must compute 800+ raw rectangles across 10+ SKY130 layers}\\
    cell.shapes(NWELL).insert(Box(-1240, 4120, 8950, 9640))\\
    cell.shapes(DIFF).insert(Box(-520, 4680, 2140, 6180))\\
    cell.shapes(POLY).insert(Box(-210, 4550, -60, 6310))\\
    cell.shapes(LICON).insert(Box(-410, 4820, -240, 4990))\\
    \textcolor{gray}{\# + manual implant enclosures, contacts, LI1, M1--M4, VIA1--VIA3...}
  };

  \node[anchor=north west, align=left, font=\scriptsize, text width=8.6cm] at (8.25, 6.94) {
    \textcolor{red!70!black}{\textbf{$\times$ Polygon \& DRC Explosion:}} 100+ manual foundry spacing/enclosure rules; one 5\,nm error triggers cascading DRC failures.\\[1.5pt]
    \textcolor{red!70!black}{\textbf{$\times$ Netlist Transcription Errors:}} Manual $W/L/n_f$ and pin coordinates easily drift from SPICE $\rightarrow$ LVS mismatch.\\[1.5pt]
    \textcolor{red!70!black}{\textbf{$\times$ No Analog Semantics:}} Symmetry, matching, and wide power rails buried inside thousands of raw box numbers.
  };

  \draw[draw=teal!75!black, fill=teal!3, rounded corners=3pt, line width=0.9pt]
    (0, 0) rectangle (17.2, 4.55);
  \node[anchor=west, font=\footnotesize\bfseries, text=teal!80!black] at (0.25, 4.25)
    {(b) \TSU{} High-Level Analog Layout API (Virtuoso XL + ModGen Paradigm)};

  \draw[draw=orange!75!black, fill=yellow!12, rounded corners=2.5pt, line width=0.7pt]
    (0.25, 0.35) rectangle (3.55, 3.85);
  \node[anchor=north, font=\scriptsize\bfseries, text=orange!80!black, align=center] at (1.9, 3.78)
    {1. Netlist Auto-Bind\\[-1pt]\tiny\normalfont (Read-Only Contract)};
  \node[anchor=north, draw=orange!50!black, fill=white, rounded corners=1.5pt, inner sep=2.5pt, font=\tiny\ttfamily, align=left, text width=2.9cm] at (1.9, 3.12) {
    M1: nfet W=4u L=0.5u\\
    \ \ nf=4 (D=OUTN G=INP)\\
    M2: nfet W=4u L=0.5u\\
    \ \ nf=4 (D=OUTP G=INN)\\
    MT: nfet W=8u L=1u...
  };
  \node[anchor=south, align=center, font=\tiny, text width=3.0cm] at (1.9, 0.45) {
    \textcolor{teal!80!black}{\textbf{\checkmark}} Exact $W,L,n_f,m$ \& nets locked automatically\\
    \textcolor{teal!80!black}{\textbf{\checkmark}} Zero sizing or wiring typos
  };

  \draw[->, >=Stealth, thick, draw=teal!75!black] (3.60, 2.1) -- (4.05, 2.1);

  \draw[draw=teal!70!black, fill=white, rounded corners=2.5pt, line width=0.75pt]
    (4.10, 0.35) rectangle (13.35, 3.85);
  \node[anchor=north, font=\scriptsize\bfseries, text=teal!80!black] at (8.72, 3.78)
    {2. LLM Writes Analog Intent ($\sim$25--60 Lines of Python)};

  \draw[draw=blue!55!black, fill=blue!4, rounded corners=2pt] (4.30, 0.55) rectangle (7.15, 3.30);
  \node[anchor=north, font=\tiny\bfseries, text=blue!75!black] at (5.72, 3.24) {(i) Matched Rows};
  \node[anchor=north, font=\tiny\ttfamily, align=center] at (5.72, 2.94) {c.row(['M1','M2',\\\ \ \ \ \ \ 'M2','M1'])};
  \draw[fill=green!35!black, draw=green!55!black, opacity=0.7] (4.55, 1.55) rectangle (6.90, 2.20);
  \foreach \x/\lbl in {4.68/M1, 5.23/M2, 5.78/M2, 6.33/M1} {
    \draw[fill=red!65!black, draw=red!85!black] (\x, 1.48) rectangle (\x+0.34, 2.27);
    \node[font=\tiny\bfseries, text=white] at (\x+0.17, 1.87) {\lbl};
  }
  \node[anchor=south, align=center, font=\tiny, text width=2.65cm] at (5.72, 0.62) {
    ABBA common-centroid,\\shared diffusion, dummies
  };

  \draw[draw=purple!55!black, fill=purple!4, rounded corners=2pt] (7.30, 0.55) rectangle (10.15, 3.30);
  \node[anchor=north, font=\tiny\bfseries, text=purple!75!black] at (8.72, 3.24) {(ii) Wells \& Snapping};
  \node[anchor=north, font=\tiny\ttfamily, align=center] at (8.72, 2.94) {c.shared\_guard(...)\\c.align\_block('top')};
  \draw[draw=teal!70!black, fill=teal!15, line width=0.9pt] (7.70, 2.02) rectangle (9.75, 2.38);
  \node[font=\tiny\bfseries, text=teal!85!black] at (8.72, 2.20) {PMOS (NWELL)};
  \draw[draw=blue!70!black, fill=blue!12, line width=0.9pt] (7.70, 1.46) rectangle (9.75, 1.82);
  \node[font=\tiny\bfseries, text=blue!85!black] at (8.72, 1.64) {NMOS (PSUB)};
  \draw[<->, >=Stealth, thin, draw=purple!75!black] (9.88, 1.82) -- (9.88, 2.02);
  \node[anchor=south, align=center, font=\tiny, text width=2.65cm] at (8.72, 0.62) {
    Auto NWELL/PSUB rings\\\& exact macro snapping
  };

  \draw[draw=teal!70!black, fill=teal!6, rounded corners=2pt] (10.30, 0.55) rectangle (13.15, 3.30);
  \node[anchor=north, font=\tiny\bfseries, text=teal!80!black] at (11.72, 3.24) {(iii) Power \& Routing};
  \node[anchor=north, font=\tiny\ttfamily, align=center] at (11.72, 2.94) {power\_ring, diff\_pair\\shield\_net, net\_rule};
  \draw[draw=teal!80!black, line width=2.2pt] (10.65, 1.50) rectangle (12.80, 2.32);
  \node[font=\tiny\bfseries, text=teal!85!black, fill=white, inner sep=0.5pt] at (11.15, 2.32) {VDD};
  \node[font=\tiny\bfseries, text=teal!85!black, fill=white, inner sep=0.5pt] at (12.30, 1.50) {VSS};
  \draw[draw=orange!85!black, line width=1.1pt] (11.15, 1.75) -- (11.55, 1.75) -- (11.55, 2.08) -- (12.30, 2.08);
  \draw[draw=orange!85!black, line width=1.1pt] (11.15, 1.92) -- (11.38, 1.92) -- (11.38, 1.92) -- (12.30, 1.92);
  \draw[draw=gray!70!black, dashed, line width=0.7pt] (11.15, 1.66) -- (12.30, 1.66);
  \node[anchor=south, align=center, font=\tiny, text width=2.65cm] at (11.72, 0.62) {
    Wide rails + multi-vias,\\matched diff \& shields
  };

  \draw[->, >=Stealth, thick, draw=teal!75!black] (13.40, 2.1) -- (13.85, 2.1);

  \draw[draw=gray!70!black, fill=gray!8, rounded corners=2.5pt, line width=0.75pt]
    (13.90, 0.35) rectangle (16.95, 3.85);
  \node[anchor=north, font=\scriptsize\bfseries, text=black!85, align=center] at (15.42, 3.78)
    {3. Deterministic\\[-1pt]Compiler};
  \node[anchor=north, draw=gray!50, fill=white, rounded corners=1.5pt, inner sep=3pt, align=center, font=\tiny, text width=2.55cm] at (15.42, 3.12) {
    \textbf{SKY130 PCells}\\
    Contacts, implants,\\
    LI1 / M1 local pins
  };
  \draw[->, >=Stealth, thin] (15.42, 2.34) -- (15.42, 2.08);
  \node[anchor=north, draw=gray!50, fill=white, rounded corners=1.5pt, inner sep=3pt, align=center, font=\tiny, text width=2.55cm] at (15.42, 2.04) {
    \textbf{L1 Constraint Router}\\
    M2--M4 tracks, vias,\\
    rings, diff, shields
  };
  \draw[->, >=Stealth, thin] (15.42, 1.24) -- (15.42, 0.98);
  \node[anchor=south, draw=teal!75!black, fill=teal!15, rounded corners=1.5pt, inner sep=2.5pt, font=\tiny\bfseries, text=teal!85!black] at (15.42, 0.48) {
    Flattened GDS
  };
\end{tikzpicture}}
\caption{Comparison between (a) direct raw GDS scripting and (b) the \TSU{} high-level analog layout API. Separating intent from polygon generation, \TSU{} binds exact SPICE netlist sizing and connectivity automatically, lets the LLM express analog placement and constraint intent in $\sim$25--60 lines of Python, and compiles deterministically through SKY130 PCells and a Manhattan (L1) constraint router into a flattened GDS.}
\label{fig:apivsgds}
\end{figure*}
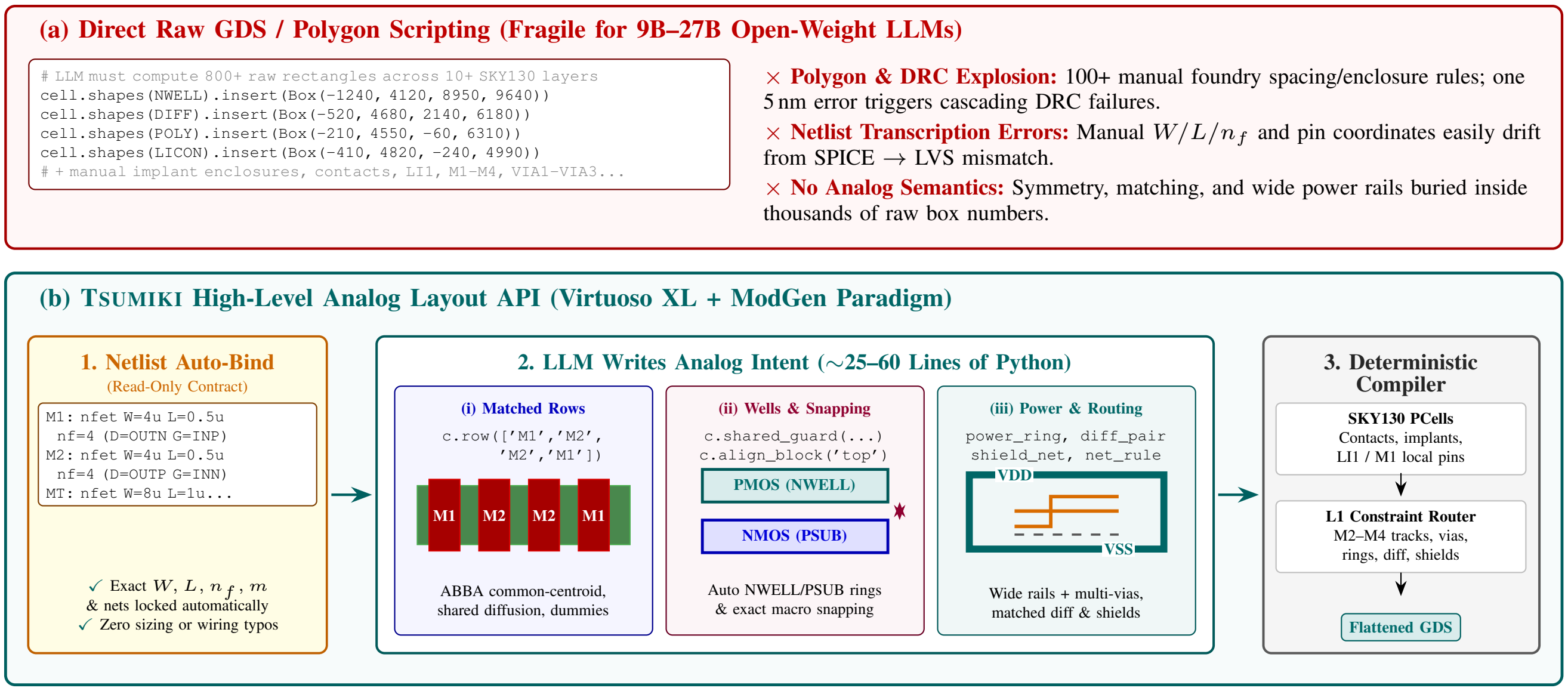

Fig.~\ref{fig:apivsgds} contrasts direct raw-GDS scripting against the \TSU{} API across three failure modes:
(1)~\emph{Polygon explosion}: even a 10-transistor OTA contains hundreds of rectangles across 10+ mask layers, where a single off-grid vertex or missing implant enclosure triggers cascading DRC errors;
(2)~\emph{Transcription errors and false passes}: retyping $W$, $L$, $n_f$, and wire coordinates causes silent LVS mismatches, and a model can fake connectivity by overlapping text labels instead of drawing wires; and
(3)~\emph{Semantic mismatch}: analog designers reason in matched rows, ABBA common-centroid ordering, shared guard rings, block alignment, wide power rings, and shielded nets---not raw coordinates.

Conversely, exposing circuit-specific macros (e.g., \texttt{place\_ota()}) reduces synthesis to template lookup and fails on unseen topologies.
\TSU{} API v1.0 sits at the abstraction level of constraint-driven custom layout tools (e.g., Virtuoso Layout XL with ModGen).
The \textbf{LLM decides} row grouping, floorplan coordinates, orientation/mirroring, shared well/guard membership, power-rail and shielding intent, and multi-round debugging; the \textbf{deterministic compiler executes} read-only SPICE netlist binding (overrides raise \texttt{TaskSpecOverrideError}), PCell emission, contact-column scaling, gridded Manhattan A$^\ast$ routing, multi-cut vias, and matched differential/shield tracks.
Section~\ref{sec:results} shows that neither side suffices alone.

\subsection{API Primitives and Analog Intent}
Each task provides subcircuit ports, SKY130 1.8-V devices, SPICE netlist, geometric constraints, and an area bound.
The LLM writes a single \texttt{def build(c):} function using the primitives in Table~\ref{tab:api} (illustrated in Listing~\ref{lst:example}).
Every unit device---and every multiplicity copy \texttt{A[0]..A[m-1]} when $m>1$---must be placed exactly once without active, poly, or MIM overlap.
Inside an unprivileged sandbox~\cite{bwrap}, the compiler instantiates SKY130 PCells, runs deterministic Manhattan routing honoring \texttt{power\_ring}, \texttt{diff\_pair}, \texttt{shield\_net}, and \texttt{net\_rule}, labels pins, and writes a flattened GDS.

\begin{table}[t]
\centering
\caption{Core Primitives of the \TSU{} High-Level Layout API}
\label{tab:api}
\setlength{\tabcolsep}{3pt}
\scriptsize
\begin{tabular}{@{}p{2.85cm}p{5.55cm}@{}}
\toprule
\textbf{Primitive} & \textbf{Analog Layout Role} \\
\midrule
\texttt{c.place(id, x, y, ...)} & Place one bound FET/MIM/resistor with rotation, mirror, flip, \texttt{start\_net}, and contact columns. \\
\texttt{c.row(ids, x, y, ...)} & Diffusion-shared multi-device row supporting ABBA common-centroid, interdigitation, and end dummies. \\
\texttt{c.shared\_guard(...)} & Wrap native NWELL/PSUB guard ring around compatible handles (enforcing distinct PFET wells). \\
\texttt{c.footprint} / \texttt{align\_block} & Query exact PCell bounding box and snap multi-block macros (\texttt{top/bottom/left/right}). \\
\texttt{c.power\_ring} / \texttt{power\_bus} & Place wide 2- or 4-sided \texttt{VDD}/\texttt{VSS} rails with automatic multi-cut via drops. \\
\texttt{c.diff\_pair(p, n, ...)} & Register differential pair for symmetric, matched-length M3/M4 routing with flanking shields. \\
\texttt{c.shield\_net(net, ...)} & Add stitched flanking \texttt{VSS}/\texttt{VDD} shield wires beside sensitive bias, clock, or high-Z nets. \\
\texttt{c.net\_rule(net, w, v)} & Set per-net M3/M4 width and multi-cut via array size for high-current paths. \\
\bottomrule
\end{tabular}
\end{table}

\begin{lstlisting}[float=t,xleftmargin=0pt,xrightmargin=0pt,framexleftmargin=0pt,framexrightmargin=0pt,linewidth=\columnwidth,caption={Representative \TSU{} program for a symmetric differential stage ($m=2$ input pair \texttt{M1[0..1]}, \texttt{M2[0..1]}) with wide power ring, matched pair, and shielded bias.},label={lst:example}]
def build(c):
    # Symmetric ABBA input pair in shared NMOS guard ring
    r_in = c.row(['M1[0]', 'M2[0]', 'M2[1]', 'M1[1]'], 0, 0,
                 guard=False, anchor='ll', start_net='TAIL')
    r_t  = c.place('MT', 0, c.snap(r_in.bbox[1] - 2.2),
                   guard=False, anchor='ll', sd_con_col=2)
    gn   = c.shared_guard('nfet', 'VSS', [r_in, r_t], margin=0.5)
    # Align PMOS load cleanly above NMOS guard ring
    px, py = c.align_block([gn], side='top', gap=2.6, align='center')
    r_ld = c.row(['M3', 'M4'], px, py, guard=False, anchor='ll')
    gp   = c.shared_guard('pfet', 'VDD', [r_ld], margin=0.5)
    # Analog power, matching, and shielding intent
    c.power_ring('VDD', 'VSS', width=1.2, margin=0.9, via_size=1.0)
    c.diff_pair('INP', 'INN')
    c.shield_net('VBIAS', shield='VSS', width=0.6)
\end{lstlisting}

\subsection{Strict GDS-Only Verifier and Repair Loop}
Because agents can misreport self-checked metrics~\cite{vibetapeout}, \TSU{} grades \emph{solely the flattened GDS file} across five deterministic gates (Fig.~\ref{fig:framework}):
(1)~\textbf{Magic DRC} ($=0$ violations on SKY130~\cite{magic}; as a cross-check, 94--100\% of Magic-clean layouts are also clean under KLayout DRC);
(2)~\textbf{Netgen LVS} (unique unmerged match of exact $W, L, n_f, m$, and connectivity~\cite{netgen});
(3)~\textbf{Analog Geometric Constraints} reconstructed from GDS polygons---differential symmetry, M3/M4 differential route balance, ABBA/BAAB common-centroid matching (including uniform \texttt{gate\_contact\_orientation} across matched fingers), end dummies, and per-net minimum width;
(4)~\textbf{Compactness and Layout Wellness (ALW)} (area $\le 1.5\times$ bound, active-area density $\rho \ge 0.10$, aspect ratio $\text{AR} \le 4.0$, and an ALW check rejecting degenerate single-row ``digital-bus'' strips\footnote{Flagged when $\ge 70\%$ of devices form an $\text{AR}\ge 4$ row with $\ge 5$ horizontal runs ($\ge 5\,\mu$m) and $\ge 5$ vertical drops ($\ge 2\,\mu$m).}); and
(5)~\textbf{Post-Layout RC-PEX + ngspice} (Magic RC extraction + typical-corner AC/DC/transient simulation~\cite{ngspice} on the simulation track).
A \textbf{FULL pass} clears all five gates simultaneously (gate~5 on RC-PEX only; structural guard/pin checks are enforced inside gate~3).
Wide-power compliance (M3/M4 \texttt{VDD}/\texttt{VSS} width $\ge 0.6\,\mu$m, multi-cut vias) is reported separately in Section~\ref{sec:visual}.
Any failing round returns compact deterministic JSON feedback for up to five rounds per run (ten on flat Hard).

\section{Dataset and Family-Separated Benchmark}
\label{sec:data}

\subsection{Circuit-Family Separation and Graph-Isomorphism Audit}
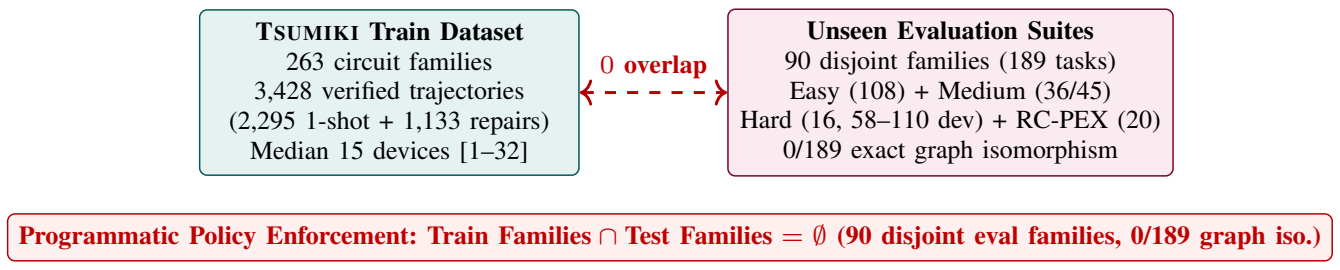
\begin{figure}[t]\centering
\resizebox{\columnwidth}{!}{\begin{tikzpicture}[node distance=3.5mm and 4mm]
  \node[api, minimum width=36mm, minimum height=14mm] (tr)
    {\textbf{\TSU{} Train Dataset}\\263 circuit families\\3,428 verified trajectories\\(2,295 1-shot + 1,133 repairs)\\Median 15 devices [1--32]};

  \node[gate, right=14mm of tr, minimum width=36mm, minimum height=14mm] (te)
    {\textbf{Unseen Evaluation Suites}\\90 disjoint families (189 tasks)\\Easy (108) + Medium (36/45)\\Hard (16, 58--110 dev) + RC-PEX (20)\\0/189 exact graph isomorphism};

  \node[below=3.5mm of $(tr.south)!0.5!(te.south)$, draw=red!70!black, fill=red!6, rounded corners=2pt, font=\scriptsize\bfseries, text=red!75!black, inner sep=3pt] (ov)
    {Programmatic Policy Enforcement: $\text{Train Families} \cap \text{Test Families} = \emptyset$ (90 disjoint eval families, 0/189 graph iso.)};

  \draw[<->, thick, dashed, draw=red!70!black] (tr.east) -- node[above, font=\scriptsize\bfseries, text=red!75!black]{$0$ overlap} (te.west);
\end{tikzpicture}}
\caption{Zero-leak topology separation in \TSU{}. Evaluation suites test strictly unseen circuit families rather than sizing sweeps of training blocks.}
\label{fig:split}
\end{figure}

Random parameter splits leak exact circuit templates between training and testing.
\TSU{} partitions strictly by \emph{circuit family} (topology template), so no test topology appears in training ($\text{Train Families} \cap \text{Test Families} = \emptyset$ across all 90 held-out families, Fig.~\ref{fig:split}).
We also checked every training netlist against every held-out netlist as labeled device--net bipartite graphs and found no isomorphic pair (shared archetypes such as two-stage OTAs appear only with distinct topologies and constraints).

\subsection{The Unified \TSU{} Training Corpus}
\begin{figure*}[t]\centering
\includegraphics[width=0.96\textwidth]{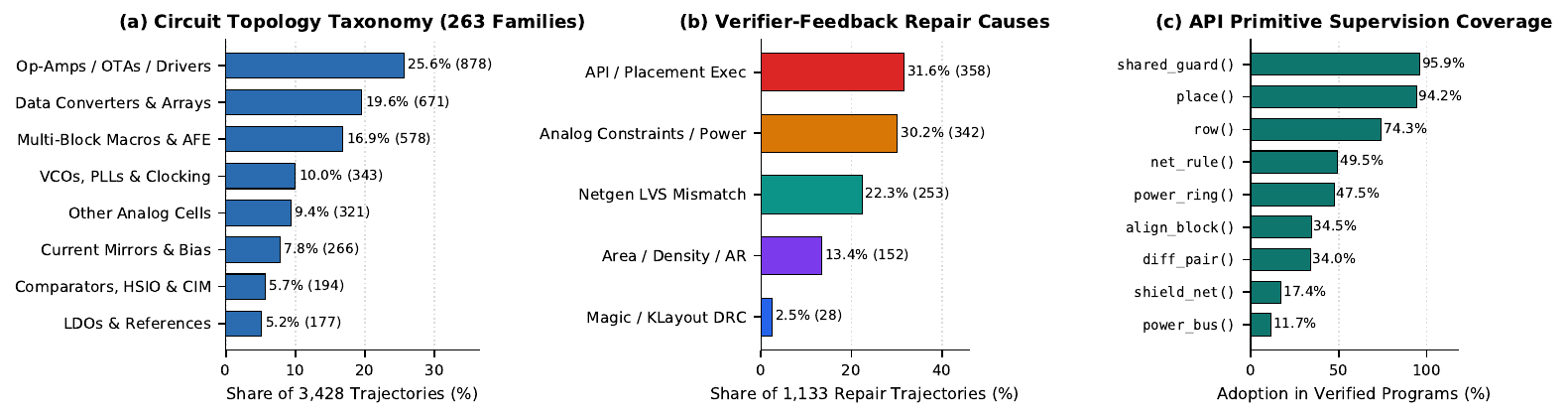}
\caption{Composition of the \TSU{} training dataset (\tsuTrainRows{} verified trajectories across 263 SKY130 families): (a)~circuit-category distribution, (b)~verifier failure categories across the 1,133 repair trajectories, and (c)~adoption frequency of high-level API primitives.}
\label{fig:databreakdown}
\end{figure*}

The corpus holds \textbf{\tsuTrainRows{} verified trajectories}---each pairing a task specification with a verified program, optionally preceded by a failed draft and its verifier report (2,666 unique verified programs across 1,446 tasks and 263 circuit families, median 15 devices).
All training data were constructed in-house on open SKY130 1.8-V devices---combining parameterized generators, hand-authored analog macros, and verifier-filtered local rollouts---and verified end-to-end by our GDS-only checker; no closed-model outputs were used.
Two-thirds (2,295) are single-shot examples mapping a specification to a passing \texttt{def build(c)}; one-third (1,133) are multi-turn repair examples pairing a real failing draft and its verifier JSON with a verified fix.
Because the API eliminates most low-level polygon errors up front, almost none of the repairs concern DRC (2.5\%): they teach placement exceptions, analog constraints, LVS debugging, and area/density fixes in roughly equal parts (Fig.~\ref{fig:databreakdown}(b)).
Fig.~\ref{fig:databreakdown}(a) and (c) summarize the circuit-category mix and API primitive coverage.

\subsection{Tiered Evaluation Benchmark (180 Tasks / 90 Families)}
Table~\ref{tab:dataset} organizes our 180 family-separated SKY130 evaluation tasks into three progressive difficulty tiers plus a 20-circuit post-layout simulation track:
\begin{itemize}
  \item \textbf{Easy (108 tasks / 39 families):} Single-block analog and AMS cells (OTAs, comparators, mixers, bandgaps, capless LDOs, SAR CDACs, R-2R/Kelvin RDACs, IDACs, VCOs, active-RC filters, PLL dividers).
  \item \textbf{Medium (36 tasks / 15 families):} Multi-block leaf macros ($<30$ devices) assembled via \texttt{align\_block} (AFEs, LDO+Ref+Amp, quad comparators, TIA+PGA chains).\footnote{Nine further macros requiring an undocumented \texttt{net\_rule} option were excluded before primary scoring so zero-shot baselines are not penalized (no primary task depends on undocumented options). Including them favors \TSU{}-27B (45/45 vs.\ 35/45 \texttt{sol}, 34/45 \texttt{terra}, 28/45 \TSU{}-9B, 25/45 \texttt{haiku}); all 45 ship publicly.}
  \item \textbf{Hard (16 tasks / 16 families, 58--110 devices):} Multi-block subsystems probing scaling beyond leaf-block training (note the 32--58 device gap), including an asynchronous SAR ADC core, 14T SRAM-CIM readout bank, 2nd-order SC $\Delta\Sigma$, LiDAR AFE+TDC, LVDS TX/RX, pipeline MDAC pair, audio AFE, and ADPLL macro.
  \item \textbf{RC-PEX Post-Layout (20 circuits / 20 families):} Magic RC extraction and typical-corner ngspice AC/DC/transient verification across 20 unseen topologies.
\end{itemize}

\begin{table}[t]
\centering
\caption{\TSU{} Training Dataset vs.\ 4-Suite Evaluation Benchmark (0\% Family Overlap, 0 Exact Graph Isomorphism)}
\label{tab:dataset}
\setlength{\tabcolsep}{3.0pt}
\footnotesize
\begin{tabular}{@{}lrrrl@{}}
\toprule
\textbf{Split / Tier} & \textbf{Tasks} & \textbf{Fams} & \textbf{Devs [Range]} & \textbf{Scope} \\
\midrule
\textbf{Train Corpus} & \textbf{1,446} & \textbf{263} & 15 [1--32] & 1-shot + repair \\
\midrule
Easy & 108 & 39 & 13 [4--22] & Single blocks \\
Medium & 36 & 15 & 14 [9--27] & Multi-block macros \\
Hard & 16 & 16 & 88 [58--110] & Large subsystems \\
RC-PEX & 20 & 20 & 14 [6--25] & Post-layout ngspice \\
\bottomrule
\end{tabular}
\end{table}

\section{Local Fine-Tuning and Verifier-Reward RL}
\label{sec:model}

\subsection{Completion-Only SFT and Training Without Truncation}
\begin{figure*}[t]\centering
\includegraphics[width=0.98\textwidth]{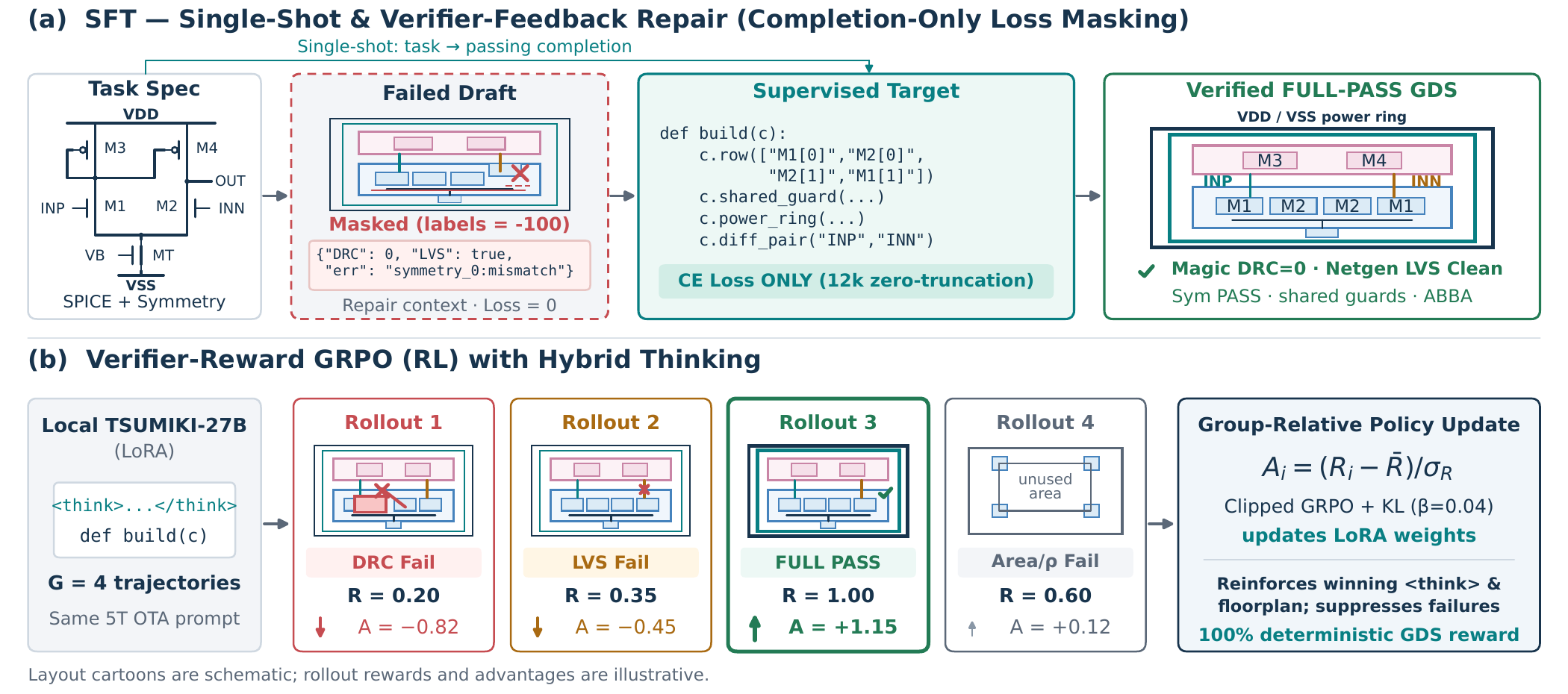}
\caption{Concrete example of \TSU{} training on a 5T differential OTA. (a)~Supervised fine-tuning (SFT) masks the task spec, broken draft, and deterministic verifier JSON (\texttt{labels = -100}), applying cross-entropy loss strictly to the verified passing \texttt{def build(c)} completion. (b)~Verifier-reward GRPO samples $G=4$ candidate trajectories per task, grades each compiled GDS deterministically, and reinforces winning \texttt{<think>} and floorplan tokens via group-relative advantages.}
\label{fig:ftmech}
\end{figure*}

Fig.~\ref{fig:ftmech}(a) illustrates our supervised fine-tuning format on a concrete 5-transistor differential OTA.
All \tsuTrainRows{} trajectories share one unified API system prompt ($\sim$1.8k tokens) with verbose chain-of-thought disabled on direct single-shot completions so the model emits executable Python directly.
Loss is computed only on the final verified \texttt{def build(c)} completion; every token in the system prompt, task JSON, failed draft, and verifier report is masked (\texttt{labels = -100}).

\TSU{}-9B is a BF16 LoRA~\cite{lora} ($r=32$) on Qwen3.5-9B~\cite{qwen} trained on one 32-GB GPU; \TSU{}-27B is an NF4 QLoRA~\cite{qlora} ($r=32$) on Qwen3.8-27B~\cite{qwen} trained across two 32-GB GPUs (Appendix Table~\ref{tab:ftconfig}).
Two implementation choices make 12k-token training practical on workstation GPUs:
(1)~we set \texttt{max\_len}=12,288 with zero truncation (truncation costs up to 20\,pp; Section~\ref{sec:results}), and
(2)~we project only unmasked hidden states through \texttt{lm\_head} in 128-token activation-checkpointed chunks, preserving exact cross-entropy parity without materializing full-vocabulary logits.

\subsection{Repair-Only Thinking and Verifier-Reward GRPO}
\label{sec:rl}
Starting from the 27B SFT checkpoint, we add two complementary post-training stages (which peak at 34\,GB and were run on a single 96-GB GPU; inference uses two 32-GB GPUs):
\begin{enumerate}
  \item \textbf{Reasoning on repair rounds only:} Enabling test-time reasoning helps multi-round debugging far more than first-shot coding. To add reasoning to repair rounds only, we continue SFT for one epoch with short, locally generated \texttt{<think>...</think>} diagnostic traces (synthesized by open Qwen3.8-27B) attached to the 1,133 repair rows, while keeping all 2,295 first-shot rows fast and non-thinking.
  \item \textbf{Verifier-Reward GRPO~\cite{grpo} (Fig.~\ref{fig:ftmech}(b)):} Across 10 iterations on 600 disjoint training tasks (120 tasks/iter, $G=4$ single-shot/repair rollouts), we grade each compiled GDS with a composite physical reward $R \in [0,1]$ (DRC, LVS, constraints, density, wide power; omitting ngspice for throughput) and update LoRA weights via clipped GRPO ($\text{LR}=10^{-5}$, $\beta=0.04$, $\epsilon=0.2$). We report the final released 10-iteration checkpoint (\textbf{-RL10}) throughout without test-set checkpoint selection, except where noted (API v1.0 re-evaluation used \textbf{-RL1}; commercial-PDK runs used \textbf{-RL7}).
\end{enumerate}

\section{Experimental Results}
\label{sec:results}
\textbf{Evaluation definitions.}
A \emph{round} is one LLM generation plus GDS-only verification.
A \emph{run} is up to five rounds on one independent seed (Round~1 is the \emph{first shot}; Rounds~2--5 are verifier-guided \emph{repairs}; flat Hard allows up to ten rounds).
We report three metrics throughout: \textbf{first-shot} (Round-1 FULL pass rate per run), \textbf{single-run} (5-round FULL pass rate per run), and \textbf{best-of-4} (fraction of tasks solved by at least one of four independent runs).
Unless noted, all runs completed with zero infrastructure failures.
Local models run on 2$\times$RTX~5090 via vLLM~\cite{vllm} (median 59--155\,s per 5-round run; $\sim$410--570 GPU-s per best-of-4).
Closed models (\texttt{gpt-6.1-sol}, \texttt{gpt-6.1-terra}, \texttt{gpt-6-luna}, \texttt{claude-haiku}; accessed Nov.--Dec.\ 2026) are called through their CLIs with tools and repository access disabled (Appendix Table~\ref{tab:ftconfig}).

\begin{figure*}[t]\centering
\includegraphics[width=0.98\textwidth]{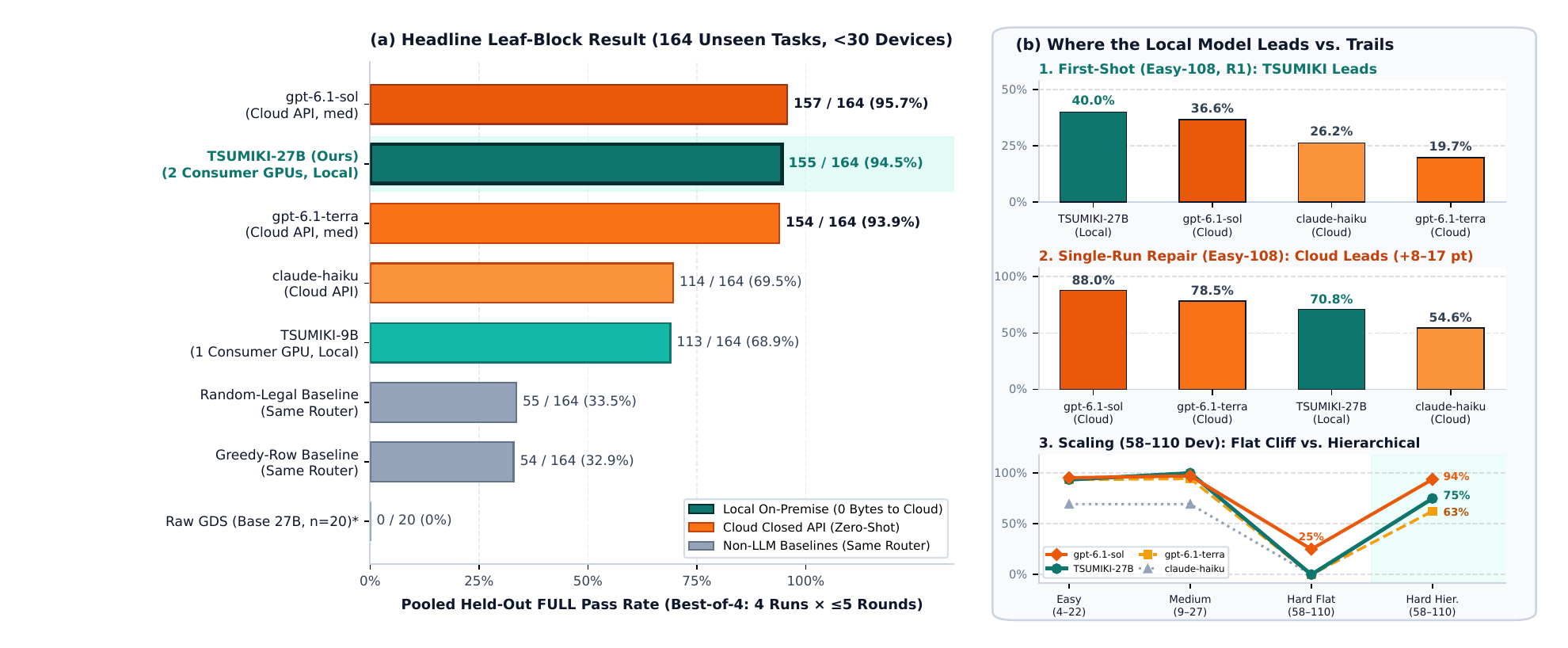}
\caption{Local \TSU{}-27B vs.\ closed and non-LLM baselines on 164 held-out leaf blocks (4 runs $\times$ $\le$5 rounds). (a)~Pooled best-of-4 FULL count (*Raw GDS evaluated on RC-PEX-20: 0/20). (b)~First-shot, single-run, and Hard-16 pass rates.}
\label{fig:scaling}
\end{figure*}

\subsection{Local Open-Weight \TSU{} vs.\ Closed and Non-LLM Baselines}
Table~\ref{tab:main} and Fig.~\ref{fig:scaling} compare \TSU{}-9B and \TSU{}-27B against non-LLM placers on the same compiler/router, zero-shot open base models, and closed commercial models.

\textbf{Parity with frontier models at leaf scale.}
\TSU{}-27B solves 155 of 164 leaf blocks (94.5\%; Wilson 95\% CI $[89.9, 97.1]$\%), including all 36 Medium macros; every solution is also KLayout-DRC clean.
Under the same four-run budget, \texttt{terra} solves 154 (93.9\%, CI $[89.1, 96.7]$\%) and \texttt{sol} 157 (95.7\%, CI $[91.5, 97.9]$\%); paired exact McNemar tests find no significant difference (vs.\ \texttt{terra}: $+0.6$\,pp, CI $[-3.7, +4.9]$, $p=1.00$; vs.\ \texttt{sol}: $-1.2$\,pp, CI $[-5.4, +2.9]$, $p=0.77$).\footnote{Paired task agreement: \TSU{}-27B shares 148 solved tasks with \texttt{terra} (7 local-only, 6 cloud-only) and 150 with \texttt{sol} (5 local-only, 7 cloud-only).}
\TSU{}-27B clearly outperforms \texttt{claude-haiku} (114/164, 69.5\%) and \texttt{gpt-6-luna} (40/108 Easy), while single-GPU \TSU{}-9B (113/164, 68.9\%; $p=1.3\times 10^{-10}$ vs.\ 27B) matches \texttt{claude-haiku}.
Random-legal and greedy-row placers using the same compiler and router reach only 54--55/164 (33\%), so roughly 61\,pp of the gain comes from the model's floorplanning, grouping, and debugging.

\textbf{Stronger first shots, weaker single-run repair.}
On Easy and Medium, \TSU{}-27B succeeds on the first shot more often than either frontier closed model (40.0\% vs.\ 36.6\% \texttt{sol} and 19.7\% \texttt{terra} on Easy; 43.1\% vs.\ 36.1\% and 18.8\% on Medium).
Conversely, frontier closed models retain a 2--24\,pp single-run repair lead across the three leaf tracks (70.8\% vs.\ 78.5--88.0\% on Easy; 76.4\% vs.\ 78.5--91.0\% on Medium; 66.3\% vs.\ 83.8--90.0\% on RC-PEX).
Within four runs, both local and cloud models approach the ceiling and \TSU{}-27B finishes level with \texttt{terra} and within two tasks of \texttt{sol}.

\textbf{Zero-shot thinking.}
On base Qwen3.8-27B, enabling thinking (6k budget) leaves first-shot accuracy low (0.7\% $\rightarrow$ 2.3\% on Easy) while roughly doubling best-of-4 across all three tracks (24.1\% $\rightarrow$ 50.9\% Easy, 30.6\% $\rightarrow$ 55.6\% Medium, 25\% $\rightarrow$ 60\% RC-PEX).\footnote{We also tested a 122B MoE checkpoint (\texttt{Qwen3.5-122B-A10B}, 10B active parameters) under the same SFT recipe, scoring 78.7\% vs.\ 89.8\% for dense \texttt{Qwen3.8-27B} SFT on Easy (confounding architecture with base generation), and therefore focus on dense 9B/27B models.}

\begin{table*}[t]
\centering
\caption{Held-Out SKY130 Benchmark Results (4 Runs $\times$ $\le$5 Rounds; Best per Column in Bold, \TSU{}-27B Shaded)}
\label{tab:main}
\setlength{\tabcolsep}{3.8pt}
\footnotesize
\begin{tabular}{@{}lccccccccc@{}}
\toprule
& \multicolumn{3}{c}{\textbf{Easy (108 Tasks)}} & \multicolumn{3}{c}{\textbf{Medium (36 Macros)}} & \multicolumn{2}{c}{\textbf{RC-PEX (20)}} & \textbf{Hard (16)}$^\ddagger$ \\
\cmidrule(lr){2-4}\cmidrule(lr){5-7}\cmidrule(lr){8-9}\cmidrule(lr){10-10}
\textbf{Model} & \textbf{first-shot} & \textbf{single-run} & \textbf{best-of-4} & \textbf{first-shot} & \textbf{single-run} & \textbf{best-of-4} & \textbf{single-run} & \textbf{best-of-4} & \textbf{Hier.\ best-of-4} \\
\midrule
Random-Legal Baseline (Same Router) & 12.7\% & 22.2\% & 34.3\% & 8.3\% & 16.0\% & 33.3\% & 17.5\% & 30.0\% & -- \\
Greedy-Row Baseline (Same Router) & 35.2\% & 35.2\% & 35.2\% & 27.8\% & 27.8\% & 27.8\% & 30.0\% & 30.0\% & 0.0\% \\
\midrule
Qwen3.8-27B Base (0-shot, Think OFF) & 0.7\% & 10.2\% & 24.1\% & 0.7\% & 9.0\% & 30.6\% & 10.0\% & 25.0\% & -- \\
Qwen3.8-27B Base (0-shot, Think ON)$^\S$ & 2.3\% & 25.2\% & 50.9\% & 3.5\% & 29.9\% & 55.6\% & 23.8\% & 60.0\% & -- \\
\midrule
\texttt{gpt-6-luna} (med) & 1.9\% & 16.9\% & 37.0\% & -- & -- & -- & -- & -- & -- \\
\texttt{claude-haiku} & 26.2\% & 54.6\% & 69.4\% & 29.2\% & 52.1\% & 69.4\% & 45.0\% & 70.0\% & -- \\
\texttt{gpt-6.1-terra} (med) & 19.7\% & 78.5\% & 93.5\% & 18.8\% & 78.5\% & 94.4\% & 83.8\% & \textbf{95.0\%} & 62.5\% \\
\texttt{gpt-6.1-sol} (med) & 36.6\% & \textbf{88.0\%} & \textbf{95.4\%} & 36.1\% & \textbf{91.0\%} & 97.2\% & \textbf{90.0\%} & \textbf{95.0\%} & \textbf{93.8\%} \\
\midrule
\TSU{}-9B (1-GPU inference) & 26.9\% & 41.0\% & 72.2\% & 25.0\% & 35.4\% & 61.1\% & 37.5\% & 65.0\% & -- \\
\rowcolor{teal!8}\TSU{}-27B (-RL10, 2-GPU inf.) & \textbf{40.0\%} & 70.8\% & 93.5\% & \textbf{43.1\%} & 76.4\% & \textbf{100.0\%} & 66.3\% & 90.0\% & 75.0\% \\
\bottomrule
\end{tabular}
\par\vspace{3pt}
\begin{minipage}{\textwidth}\scriptsize
$^\ddagger$Hierarchical M3--M5 composition graded by the flat verifier; flat monolithic results (0--4/16) appear in Table~\ref{tab:hard}.
$^\S$Base 27B Think ON had 4/432 timeouts on Easy-108 (counted as failures); all other entries had zero infrastructure failures. Percentages use round-half-up.
\end{minipage}
\end{table*}

\begin{figure*}[t]\centering
\includegraphics[width=0.86\textwidth]{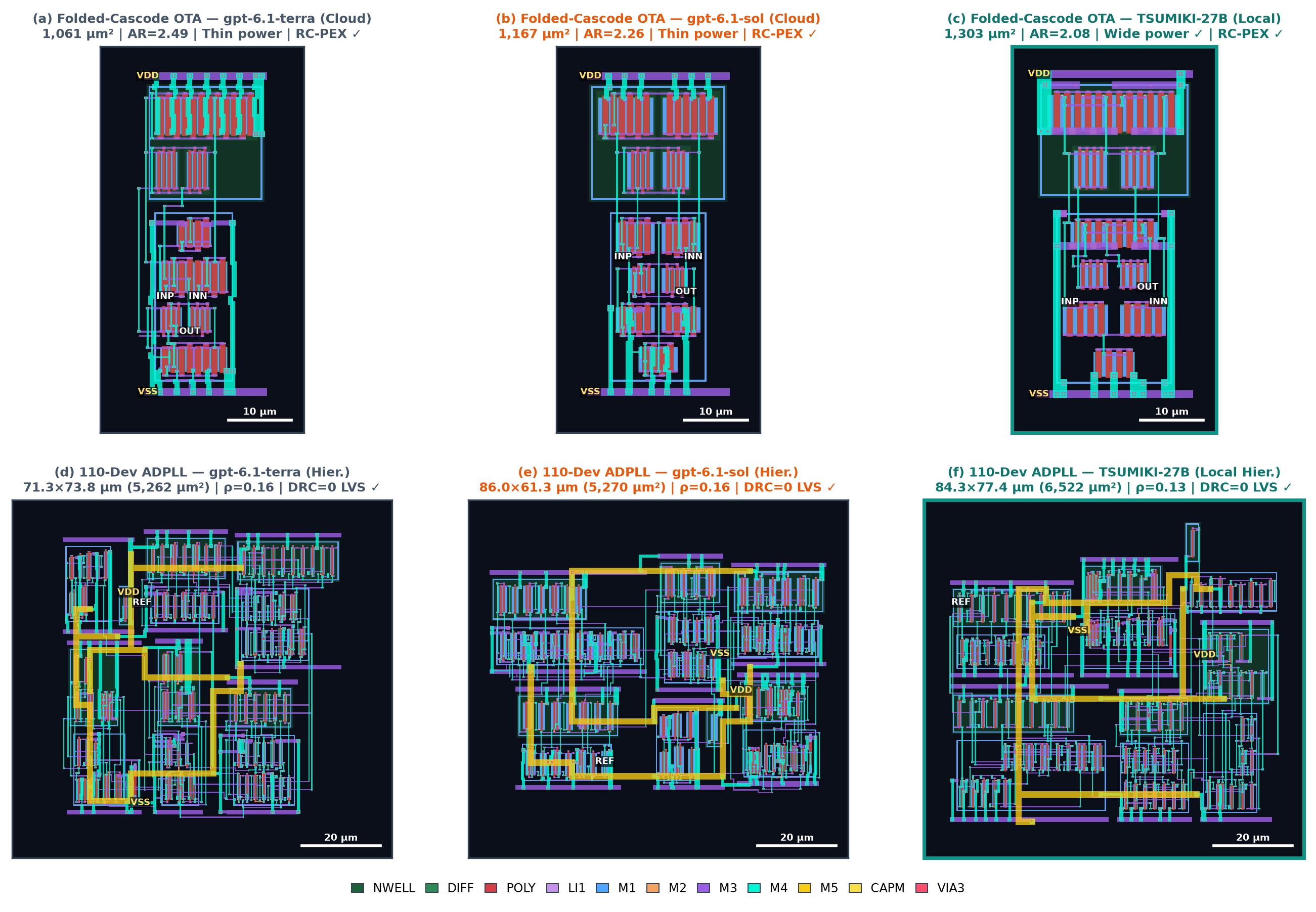}
\caption{Matched-scale SKY130 masks across \texttt{gpt-6.1-terra}, \texttt{gpt-6.1-sol}, and local \TSU{}-27B (right, teal border; all DRC=0, LVS clean; matched scale bars per row). Top (a)--(c): Folded-Cascode OTA (baseline cloud vs.\ shipped API v1.0 local defaults). Bottom (d)--(f): 110-device ADPLL via hierarchical compilation (M5 overlay in yellow).}
\label{fig:gallery}
\end{figure*}

\subsection{Controlled Ablations and Post-Layout RC-PEX Verification}
Table~\ref{tab:ablation} isolates each component across Easy (108), Medium (36), and RC-PEX (20):
\begin{itemize}
  \item \textbf{The API is essential:} Without it, zero-shot 27B writing raw \texttt{gdstk} executes on 45\% of circuits yet passes 0 of 20 on DRC, LVS, and RC-PEX.
  \item \textbf{Repair trajectories matter most:} Dropping the 1,133 repair trajectories costs \TSU{}-9B 27\,pp on Easy best-of-4 and collapses first-shot accuracy from 26.9\% to 7.2\%, even though first shots are never repairs (on RC-PEX, no-repair edges out Full 9B at 14/20 vs.\ 13/20 best-of-4 while dropping from 37.5\% to 26.3\% single-run).
  \item \textbf{Training without truncation matters:} Truncating at 8k tokens silently drops 297 trajectories (mostly long multi-block repairs), costing 20\,pp on Easy and 15\,pp on RC-PEX.
  \item \textbf{Family coverage has not saturated:} Scaling \TSU{}-9B from 25\% to 50\% to 100\% of training families monotonically lifts Easy (20.4\% $\rightarrow$ 38.0\% $\rightarrow$ 72.2\%), Medium (27.8\% $\rightarrow$ 38.9\% $\rightarrow$ 61.1\%), and RC-PEX (30.0\% $\rightarrow$ 35.0\% $\rightarrow$ 65.0\%).
  \item \textbf{Verifier GRPO lifts macro and single-run reliability:} Over its parent (Repair-Only Thinking SFT, row~6), -RL10 raises best-of-4 by +2.8\,pp on Easy and +11.1\,pp on Medium (to 36/36), lifting pooled leaf success by +9 tasks over base SFT (155 vs.\ 146/164; 13 RL-only, 4 SFT-only, exact McNemar $p=0.049$). Versus -RL1 (152/164, $p=0.58$), -RL10 raises single-run pass rates by +4.4/+16.0/+12.5\,pp (Easy/Medium/RC-PEX), while RC-PEX best-of-4 slips from 20/20 to 18/20 because the GRPO reward omits ngspice simulation.
\end{itemize}
Across all 20 post-layout ngspice circuits, fine-tuning lifts typical-corner passes from 5/20 (zero-shot API) to 17--20/20 (18/20 for -RL10; 20/20 for repair-only thinking SFT; 13/20 for \TSU{}-9B vs.\ 14/20 \texttt{claude-haiku}).
Appendix Table~\ref{tab:pex} lists representative post-layout AC/DC/transient measurements (e.g., a first-shot 2-stage Miller OTA achieving 77.0\,dB gain, 100.8\,MHz UGBW, 67.7$^\circ$ PM, and 0.32\,mV offset).

\begin{table*}[t]
\centering
\caption{Controlled Component Ablations: (a)~27B Post-Training Progression and (b)~9B Data/Context Ablations (All on Easy-108, Medium-36, RC-PEX-20; Best per Section in Bold)}
\label{tab:ablation}
\setlength{\tabcolsep}{5pt}
\footnotesize
\begin{tabular}{@{}lcccc@{}}
\toprule
\textbf{Variant} & \textbf{Easy first-shot} & \textbf{Easy best-of-4} & \textbf{Medium (36) best-of-4} & \textbf{RC-PEX (20) best-of-4} \\
\midrule
\multicolumn{5}{@{}l@{}}{\textit{\textbf{(a) Qwen3.8-27B Post-Training Progression}}} \\
Raw GDS scripting (\texttt{gdstk}, no API) & -- & -- & -- & 0.0\% (0/20) \\
API only (0-shot, Think OFF) & 0.7\% & 24.1\% & 30.6\% & 25.0\% (5/20) \\
API + Thinking (0-shot, 6k budget) & 2.3\% & 50.9\% & 55.6\% & 60.0\% (12/20) \\
+ SFT (263 families, 12k) & 38.2\% & 89.8\% & 88.9\% & 85.0\% (17/20) \\
\quad $\hookrightarrow$ + Verifier GRPO (non-thinking, 3 iters, parallel branch) & 43.1\% & 89.8\% & 91.7\% & 90.0\% (18/20) \\
\quad $\hookrightarrow$ + Repair-Only Thinking SFT (parallel branch) & 41.7\% & 90.7\% & 88.9\% & \textbf{100.0\% (20/20)} \\
\quad\quad $\hookrightarrow$ + Verifier GRPO (1 iter, -RL1) & \textbf{45.1\%} & 91.7\% & 94.4\% & 95.0\% (19/20) \\
\rowcolor{teal!8}\quad\quad $\hookrightarrow$ + Verifier GRPO (10 iters, -RL10 / \TSU{}-27B) & 40.0\% & \textbf{93.5\%} & \textbf{100.0\%} & 90.0\% (18/20) \\
\midrule
\multicolumn{5}{@{}l@{}}{\textit{\textbf{(b) Qwen3.5-9B Controlled Data \& Context Ablations}}} \\
25\% of training families & 1.2\% & 20.4\% & 27.8\% & 30.0\% (6/20) \\
50\% of training families & 3.2\% & 38.0\% & 38.9\% & 35.0\% (7/20) \\
Single-shot data only (no repairs) & 7.2\% & 45.4\% & 58.3\% & \textbf{70.0\% (14/20)} \\
8k context truncation & 12.5\% & 51.9\% & 55.6\% & 50.0\% (10/20) \\
\rowcolor{teal!8}Full \TSU{}-9B (100\% families, 12k) & \textbf{26.9\%} & \textbf{72.2\%} & \textbf{61.1\%} & 65.0\% (13/20) \\
\bottomrule
\end{tabular}
\end{table*}

\subsection{Mask Quality and Compiler Upgrades}
\label{sec:visual}
\begin{figure}[t!]\centering
\includegraphics[width=0.96\columnwidth]{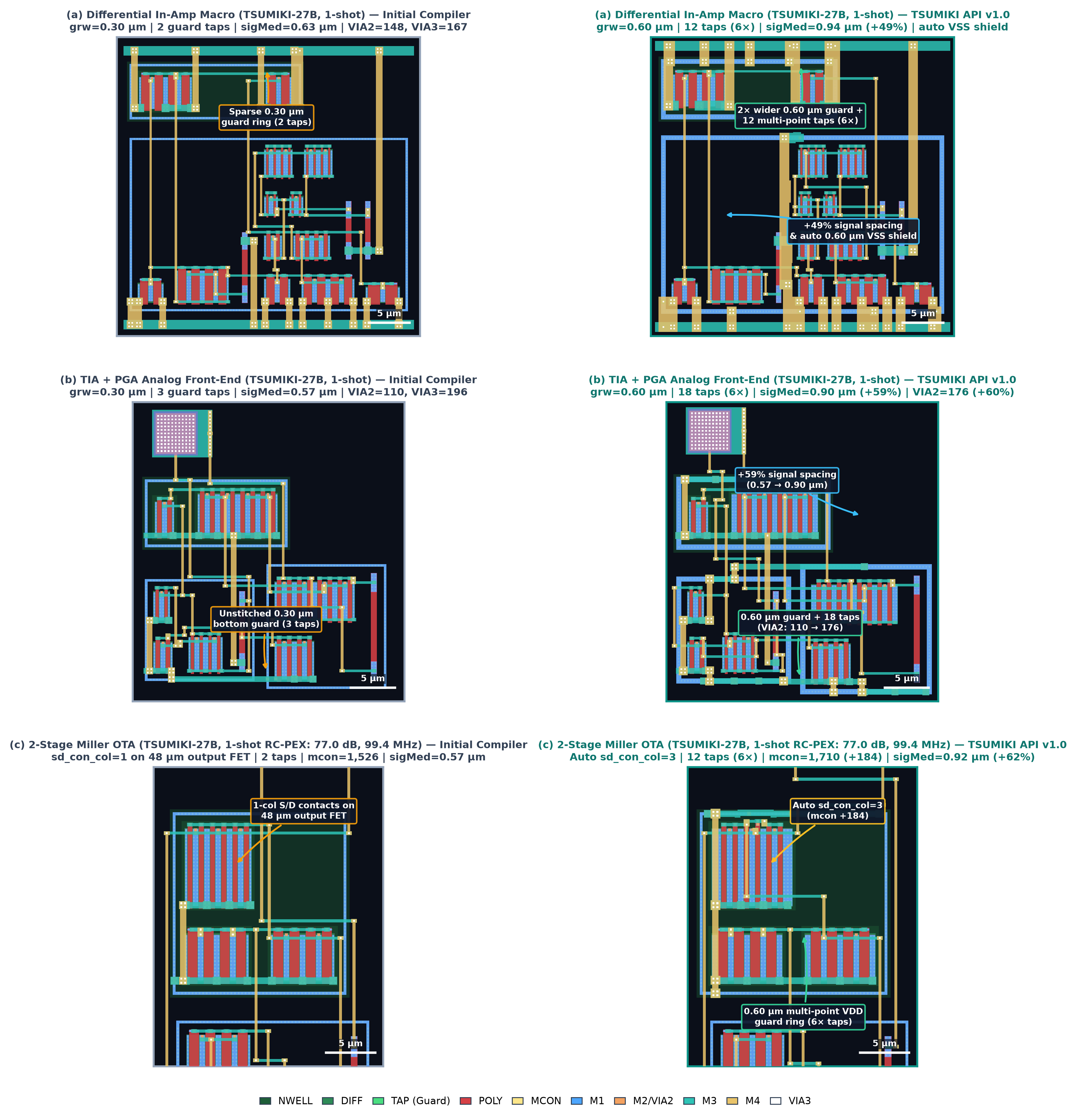}
\caption{Upgrading the compiler under a frozen model on three Round-1 \TSU{}-27B programs (baseline left vs.\ API v1.0 right): $6\times$ guard-ring taps, +49--62\% signal spacing, automatic \texttt{VSS} differential shields, and wide power drops from identical Python intent.}
\label{fig:hardening}
\end{figure}

Fig.~\ref{fig:gallery} compares verified SKY130 masks from \texttt{terra}, \texttt{sol}, and \TSU{}-27B at matched physical scale.
On the RC-PEX-verified Folded-Cascode OTA, all three pass DRC, LVS, and ngspice; the local mask (Fig.~\ref{fig:gallery}c, API v1.0 defaults) delivers bilateral mirror symmetry alongside wide M3/M4 power rails, thick vertical drops, and $0.60\,\mu$m guard rings at 11--23\% area overhead ($1{,}303\,\mu\text{m}^2$ vs.\ $1{,}061$--$1{,}167\,\mu\text{m}^2$ cloud baseline and $1{,}173\,\mu\text{m}^2$ local baseline).
On the 110-device ADPLL subsystem, all three produce DRC- and LVS-clean layouts of similar size.

Because \TSU{} separates analog intent from polygon emission, physical defaults---$0.60\,\mu$m guard rings, coupling-aware signal spacing, automatic \texttt{VSS} shields on \texttt{diff\_pair()}, wide power drops, and auto-scaled wide-FET contacts---live in the compiler and upgrade frozen model outputs directly.
Recompiling 14 passing \TSU{}-9B programs under API v1.0 yields $6\times$ more guard-ring taps, 27\% wider signal spacing, and 50\% wider power drops with zero regressions (14/14 pass); on 14 Round-1 passing \TSU{}-27B programs (Fig.~\ref{fig:hardening}), tap density rises $6\times$ and signal spacing by up to 62\%, with 12/14 remaining DRC+LVS-clean and 11/14 passing FULL+wide-power without a repair round.
Re-evaluating all 164 leaf tasks under API v1.0 without retraining (-RL1) retains 144/164 (87.8\%) Magic-only FULL (139/144 [96.5\%] wide-power compliant; 141/164 [86.0\%] dual Magic+KLayout DRC), 4.9\,pp below the baseline compiler ($-11.1$\,pp on Medium) due to tighter routing congestion under thicker default rails.

\subsection{Scaling to 58--110 Devices (Hard-16)}
\label{sec:hard}
Table~\ref{tab:hard} evaluates our 16 unseen Hard subsystems (58--110 devices) under flat monolithic synthesis (M1--M4, 4 runs $\times$ $\le$10 rounds, 240\,s router CPU) and hierarchical subcircuit compilation: partitioning each netlist along its labeled subcircuits into 11--23-device leaves, synthesizing each leaf with the same leaf model (best-of-4, stopping on first pass), assembling deterministically on M3--M5, and grading the flattened GDS with the same flat verifier.

\textbf{Flat synthesis hits a cliff.}
\texttt{sol} drops from 95--97\% on leaf blocks to 4/16 FULL (12/16 DRC+LVS, 9/16 Gate~4, with the remaining five failing analog constraints); every other monolithic model---including \TSU{}-27B with a 32k-token output budget---scores 0/16 (Table~\ref{tab:hard}a).
Without the API, \texttt{terra} solves none (0/48 runs), and raising router CPU to 600\,s on the three hardest subsystems removes timeouts while leaving 80--92\% of rounds failing with flat \texttt{RoutingError}.

\textbf{Hierarchy breaks the cliff.}
Pairing the leaf model with deterministic M3--M5 subcircuit assembly lifts \TSU{}-27B to 12/16 FULL (75.0\%, Wilson CI $[50.5, 89.8]$\%) and 13/16 DRC+LVS (77/80 leaves, 385 calls; the 13th misses $\rho\ge 0.10$ at 0.0998), comparable to \texttt{terra} (10/16, 462 calls) and within three of \texttt{sol} (15/16, 246 calls; Table~\ref{tab:hard}b).
Under the same partitioner and assembler, Greedy-Row scores 0/16 (22/80 leaves), confirming that decomposition alone does not solve these subsystems; leaf quality decides.
\texttt{terra} completes as many all-leaf subsystems as \TSU{}-27B (13) but loses three in top-level routing because wider leaves block channels.
To test generalization without assembler tuning, we authored six further unseen 70--90-device subsystems before any run (dual bio-AFE, 3-bit flash ADC, quadrature CP-PLL, dual LDO PMIC, RF I/Q RX, SC biquad+PGA): the frozen pipeline passes 6/6 FULL with \TSU{}-27B (27/27 leaves, 143 calls, CI $[61.0, 100]$\%) vs.\ 0/6 for Greedy-Row.

\begin{table}[t]
\centering
\caption{Hard-16 Results (16 Unseen 58--110-Device Subsystems): Flat vs.\ Hierarchical Compilation (Flat Verifier; Best in Bold)}
\label{tab:hard}
\setlength{\tabcolsep}{1.6pt}
\scriptsize
\begin{tabular}{@{}lcccc@{}}
\toprule
\textbf{Method / Model (Calls)} & \textbf{Exec / Leaves} & \textbf{DRC+LVS} & \textbf{Gate~4} & \textbf{FULL} \\
\midrule
\multicolumn{5}{@{}l@{}}{\textit{\textbf{(a) Flat Monolithic (M1--M4, 4 Runs $\times$ $\le$10 Rounds; Col.\ 2 = Exec)}}} \\
\texttt{gpt-6.1-terra} (No API)$^\star$ & 0/16 & 0/16 & 0/16 & 0/16 \\
\TSU{}-27B (4k output limit) & 0/16 & 0/16 & 0/16 & 0/16 \\
\TSU{}-27B (32k output limit) & 0/16 & 0/16 & 0/16 & 0/16 \\
\texttt{claude-haiku} & 14/16 & 1/16 & 0/16 & 0/16 \\
\texttt{gpt-6-luna} (med) & 13/16 & 2/16 & 0/16 & 0/16 \\
\texttt{gpt-6.1-terra} (med) & 10/16 & 6/16 & 3/16 & 0/16 \\
\texttt{gpt-6.1-sol} (med) & \textbf{15/16} & \textbf{12/16} & \textbf{9/16} & \textbf{4/16} \\
\midrule
\multicolumn{5}{@{}l@{}}{\textit{\textbf{(b) Hierarchical Subcircuit (M3--M5; Col.\ 2 = Leaves [All-Leaf])$^\ddagger$}}} \\
Greedy-Row + Hier.\ (0) & 22/80 (0/16) & 0/16 & 0/16 & 0/16 \\
\texttt{gpt-6.1-terra} + Hier.\ (462) & 77/80 (13/16) & 10/16 & 10/16 & 10/16 \\
\rowcolor{teal!8}\TSU{}-27B + Hier.\ (385) & 77/80 (13/16) & 13/16 & 12/16 & 12/16 \\
\texttt{gpt-6.1-sol} + Hier.\ (246) & \textbf{79/80 (15/16)} & \textbf{15/16} & \textbf{15/16} & \textbf{15/16} \\
\bottomrule
\end{tabular}
\par\vspace{2pt}
\begin{minipage}{\columnwidth}\scriptsize
$^\star$3 runs (48 trials). $^\ddagger$Flattened GDS graded by the flat Magic/Netgen/ALW verifier (best-of-4 leaf budget, stopping on first pass; parentheses show total leaf calls). Top-level assembly uses M5 above the flat API's M4 ceiling and was developed on Hard-16 with local leaves.
\end{minipage}
\end{table}

\section{Zero-Retraining Transfer to Commercial PDKs}
\label{sec:crossnode}
Because the \TSU{} API is process-independent, moving to a confidential foundry PDK requires only swapping the compiler backend: technology file, foundry PCell wrappers, gridded router, and a DRC-cleanup pass that snaps off-grid vertices, merges colliding vias, and fills sub-minimum notches without moving devices.
We evaluate the 7-iteration SKY130 checkpoint (-RL7), with weights, prompt, and API unchanged, on the same 32 analog topologies across two anonymized foundry nodes---commercial 65-nm planar CMOS ($\rho \ge 0.18$) and 16-nm FinFET ($\rho \ge 0.08$), both with area $\le 1.35\times$---graded on-premise by Calibre DRC/LVS.
Because API v1.0 spacing literals are in absolute micrometers while BEOL metal pitch shrinks $\sim 3\times$ from 130\,nm to 16\,nm, the 16-nm backend applies a fixed a-priori $0.35\times$ pitch scaling to \texttt{gap}, \texttt{margin}, and \texttt{width} (dropping 130-nm \texttt{inter\_sd\_l}) with zero retraining and zero extra LLM calls.

\textbf{Transfer results (Table~\ref{tab:crossnode}).}
On commercial 65-nm CMOS, \TSU{}-27B (-RL7) passes 18/32 (56\%) FULL under Calibre (22/32 DRC, 28/32 LVS, 10/32 first-shot any-of-4); disabling backend DRC cleanup on a 16-circuit subset leaves 10/16 (63\%) LVS-clean, confirming that most placements are structurally valid before cleanup.
On commercial 16-nm FinFET, the pitch-scaled 16-nm backend passes 11/32 (34\%) FULL (12/32 DRC, 14/32 LVS), up $5.5\times$ from 2/32 (6\%) without pitch scaling: unscaled, the model still produces valid structures (14/32 LVS, 7/16 pre-cleanup LVS) but shrinks spacing literals by only 14--22\% (130-nm spacing inertia) and fails FinFET compactness gates.
Of the 14 programs that compile cleanly after blind post-hoc rescaling without an LLM repair round, 11 (79\%) pass FULL.
This shows that analog floorplanning knowledge transfers from open SKY130 down to 16-nm FinFET once spacing units match the node; dedicated on-premise commercial fine-tuning and controlled commercial-node baseline comparisons remain future work.

\begin{table}[t]
\centering
\caption{On-Premise Zero-Retraining Transfer of \TSU{}-27B (-RL7) to Commercial 65-nm and 16-nm FinFET PDKs (32 Topologies/Node, Calibre DRC+LVS+Density, 4 Runs $\times$ 5 Rounds)}
\label{tab:crossnode}
\setlength{\tabcolsep}{0.6pt}
\scriptsize
\begin{tabular}{@{}llccccc@{}}
\toprule
\textbf{Node} & \textbf{Configuration} & \textbf{1st-shot$^\dagger$} & \textbf{DRC} & \textbf{LVS} & \textbf{FULL} & \textbf{No-Clean}$^\star$ \\
\midrule
65-nm Planar & \cellcolor{teal!8}\TSU{}-27B (-RL7) & \cellcolor{teal!8}10/32 & \cellcolor{teal!8}22/32 & \cellcolor{teal!8}28/32 & \cellcolor{teal!8}\textbf{18/32 (56\%)} & \cellcolor{teal!8}10/16 (63\%) \\
($\rho\!\ge\!0.18$) & & & & & & \\
\midrule
16-nm FinFET & \cellcolor{teal!8}\TSU{}-27B (0.35$\times$)$^\ddagger$ & \cellcolor{teal!8}-- & \cellcolor{teal!8}12/32 & \cellcolor{teal!8}14/32 & \cellcolor{teal!8}\textbf{11/32 (34\%)} & \cellcolor{teal!8}-- \\
($\rho\!\ge\!0.08$) & \;\;w/o 0.35$\times$ pitch & 2/32 & 11/32 & 14/32 & 2/32 (6\%) & 7/16 (44\%) \\
\bottomrule
\end{tabular}
\par\vspace{2pt}
\begin{minipage}{\columnwidth}\scriptsize
$^\dagger$First-shot pass in any of 4 runs.
$^\star$\texttt{No-Clean}: LVS-clean rate on the 16-circuit subset with backend DRC cleanup disabled.
$^\ddagger$Fixed $0.35\times$ pitch scaling applied inside the 16-nm compiler when re-grading the final program of each of the 128 saved 16-nm runs (zero extra LLM calls; 14/32 compile cleanly, 11/14 pass FULL).
\end{minipage}
\end{table}

\section{Limitations and Conclusion}
\label{sec:conclusion}

\subsection{Limitations and API v2 Roadmap}
(1)~\emph{Checkpoints and compiler alignment:} Headline SKY130 tables evaluate -RL10 on the baseline compiler, whereas the full API v1.0 re-evaluation used -RL1 (Section~\ref{sec:visual}) and commercial runs used -RL7; evaluating the exact shipped pair (-RL10 + API v1.0) and closed baselines under API v1.0 remains future work.
(2)~\emph{Hierarchical assembler:} Developed on Hard-16 with local leaves and routing on M5 above the flat API's M4 ceiling; closed-model runs on the six frozen-assembler holdouts and a flat-plus-M5 control remain open.
(3)~\emph{Verification and commercial scope:} RC-PEX checks typical-corner functional bounds rather than schematic-to-post-layout deltas or PVT/Monte-Carlo/EM-IR signoff; commercial evaluations cover block-level Calibre DRC/LVS/density without commercial fine-tuning or controlled commercial baselines.
(4)~\emph{Reproducibility:} Training uses a single seed, and the \tsuTrainRows{}-trajectory lab training set and NDA-protected commercial PDK backends cannot be released.
(5)~\emph{Prompt sensitivity:} Removing optional \texttt{power\_ring}/\texttt{diff\_pair}/\texttt{shield\_net} hints on the 58-task AMS split of Easy-108 ties \TSU{}-27B (-RL1) and \texttt{terra} on DRC+LVS+constraints (57/58), while \texttt{terra} leads FULL by 10\,pp (96.6\% vs.\ 86.2\%) on compactness.
API v2 will add pitch-normalized coordinates, native 2-D matching arrays, explicit dummy primitives, electrically aware wire sizing, and first-class hierarchical blocks.

\subsection{Conclusion}
\TSU{} demonstrates that co-designing a netlist-bound analog layout API with verified repair supervision lets an open-weight 27B model on two consumer GPUs solve held-out SKY130 leaf blocks statistically on par with frontier closed models, while a 9B model on one GPU matches \texttt{claude-haiku}.
Hierarchical subcircuit composition extends local synthesis to 58--110-device subsystems where flat synthesis fails for every model, and swapping only the compiler backend transfers a SKY130-trained checkpoint onto confidential commercial 65-nm planar and 16-nm FinFET PDKs without retraining.
Pitch-normalized coordinates (API v2) and dedicated on-premise commercial fine-tuning are the natural next steps for production FinFET deployment.


\clearpage
\onecolumn
\appendix
\renewcommand{\thetable}{A\arabic{table}}
\setcounter{table}{0}
\section{Training, Sampling, and Post-Layout Measurements}

Table~\ref{tab:ftconfig} summarizes training, inference, and closed-model evaluation settings across all models.
Table~\ref{tab:pex} details typical-corner post-layout ngspice RC-PEX measurements across eight representative circuits generated by local \TSU{}-27B.

\begin{table}[h!]
\centering
\caption{Training, Inference, and Closed-Model Evaluation Configuration}
\label{tab:ftconfig}
\setlength{\tabcolsep}{6pt}
\footnotesize
\begin{tabular}{@{}lcc@{}}
\toprule
\textbf{Setting} & \textbf{\TSU{}-9B} & \textbf{\TSU{}-27B} \\
\midrule
Base Model & Qwen3.5-9B & Qwen3.8-27B \\
Adapter / Precision & BF16 LoRA ($r=32$) & NF4 QLoRA ($r=32$) \\
Targets ($\alpha=64$) & All Attn + MLP & All Attn + MLP (159M) \\
Optimizer / LR & \texttt{adamw} / $10^{-4}$ & \texttt{paged\_adamw\_8b} / $8\times 10^{-5}$ \\
Steps / Context & 430 (2 ep) / 12,288 & 430 (2 ep) / 12,288 \\
SFT Hardware / Time & 1$\times$RTX 5090 / \ninebGpuH{}\,h & 2$\times$RTX 5090 / 9.4\,h \\
Post-Training (RL) & -- & 1$\times$96\,GB (34\,GB peak) \\
\midrule
\multicolumn{3}{@{}l@{}}{\textit{\textbf{Local Inference (vLLM, 4 fixed seeds)}}} \\
Sampling & $T\!=\!0.7$, top-$p\!=\!0.8$, top-$k\!=\!20$ & $T\!=\!0.7$, top-$p\!=\!0.8$/$0.95$ (think), top-$k\!=\!20$ \\
Output / Context & 4,096 code / 16k window & 4,096 code + 2,048 repair think / 16k \\
\midrule
\multicolumn{3}{@{}l@{}}{\textit{\textbf{Closed-Model Baselines (CLI, tools disabled, no repo access, Nov.--Dec.\ 2026)}}} \\
\texttt{codex-cli 0.162.1} & \multicolumn{2}{c}{\texttt{gpt-6.1-sol / terra}, \texttt{gpt-6-luna}; \texttt{reasoning="medium"} (provider defaults)} \\
\texttt{Claude Code 2.1.333} & \multicolumn{2}{c}{\texttt{-{}-model haiku} alias (provider-resolved Haiku, default sampling; snapshot ID unexposed)} \\
\bottomrule
\end{tabular}
\end{table}

\begin{table}[h!]
\centering
\caption{Representative Post-Layout ngspice RC-PEX Measurements (Local \TSU{}-27B -RL10, Baseline Compiler, All 8/8 Wide-Power Compliant, Typical Corner)}
\label{tab:pex}
\setlength{\tabcolsep}{6pt}
\footnotesize
\begin{tabular}{@{}lccl@{}}
\toprule
\textbf{Unseen Circuit} & \textbf{Devs} & \textbf{Area ($\mu$m$^2$)} & \textbf{Measured Post-Layout ngspice RC-PEX (Pass Spec)} \\
\midrule
2-Stage Miller OTA & 10 & 1,413 & $A_0 = 77.0$\,dB ($\ge 45$), UGBW $= 100.8$\,MHz ($\ge 5$), PM $= 67.7^\circ$ ($\ge 45^\circ$), $V_\text{os}=0.32$\,mV \\
5T Differential OTA$^\dagger$ & 6 & 450 & $A_0 = 42.0$\,dB ($\ge 20$), UGBW $= 83.1$\,MHz ($\ge 5$), CMRR $= 58.0$\,dB ($\ge 30$), $V_\text{os}=1.95$\,mV \\
Folded-Cascode OTA & 11 & 1,173 & $A_0 = 63.8$\,dB ($\ge 35$), UGBW $= 74.7$\,MHz ($\ge 5$), PM $= 68.2^\circ$ ($\ge 50^\circ$), $V_\text{os}=0.17$\,mV \\
Cascode Current Mirror & 7 & 541 & Current ratio $= 1.997$ ($1.7$--$2.3$), $R_\text{out} = 8.40$\,M$\Omega$ ($\ge 0.5$\,M$\Omega$) \\
CMOS Voltage Ref. & 17 & 2,917 & $V_\text{ref} = 0.884$\,V ($0.75$--$1.25$), line reg $= 23.4$\,mV/V ($\le 40$), $I_\text{DD} = 47.3\,\mu$A \\
3-Stage Ring VCO & 16 & 653 & $f_\text{osc} = 280.4$\,MHz ($50$--$1500$\,MHz), $V_\text{pp} = 1.81$\,V ($\ge 1.3$\,V) \\
Dynamic Comparator & 11 & 411 & Differential swing $\pm 1.80$\,V ($\ge 1.4$\,V), reset $= 1.80$\,V ($\ge 1.6$\,V) \\
3-Bit R-2R DAC & 18 & 1,171 & Monotonic $0.00 \rightarrow 1.571$\,V ($\ge 1.35$\,V FS), min step $= 0.216$\,V ($\ge 0.12$\,V) \\
\bottomrule
\multicolumn{4}{@{}l@{}}{\scriptsize $^\dagger$Includes 5 OTA transistors plus 1 diode-connected tail-bias FET (6 devices total).}
\end{tabular}
\end{table}

\end{document}